\documentclass[preprint,authoryear,review,12pt]{elsarticle} 

\usepackage[top=2.5cm,bottom=2.5cm,left=2.5cm,right=2.5cm]{geometry}
\usepackage{amssymb}
\usepackage{graphicx}
\graphicspath{ {./images/} }
\usepackage{multirow} 
\usepackage[centertags]{amsmath} \usepackage{amsfonts}
\usepackage{amsthm}
\usepackage{textcomp}
\usepackage{dblfloatfix}
\usepackage{caption}
\usepackage{cleveref}
\usepackage{subcaption}
\usepackage{lineno}
\DeclareMathAlphabet{\mathpzc}{OT1}{pzc}{m}{it}
\usepackage{amsmath}
\usepackage{bbm}
\usepackage[mathscr]{euscript}
\usepackage{gensymb}
\usepackage{color}
\usepackage{threeparttable}
\usepackage{float} 
\usepackage{blindtext}
\usepackage{multicol}
\usepackage{amsmath}
\usepackage{bm}
\usepackage{adjustbox}
\usepackage{url}
\biboptions{authoryear,round,semicolon,sort}
\journal{Coastal Engineering}

\newcommand{\Expect}{{\rm I\kern-.3em E}}

\begin{document}

\begin{frontmatter}




\title{Deep learning for community-scale emulation of hurricane-driven coastal flooding with generalized stratified sampling}

\author[UTA]{Liuyun Xu}
\ead{liuyun.xu@uta.edu}
\author[Chungbuk]{Sejin Kim\corref{cor1}}
\ead{sejinkim@chungbuk.ac.kr}
\author[Umich]{Seokmin Son}
\ead{seokmins@umich.edu}
\author[Umich]{Jeremy Bricker}
\ead{jeremydb@umich.edu}
\author[Umich]{Seymour M.J. Spence}
\ead{smjs@umich.edu}
\cortext[cor1]{Corresponding author}

\address[UTA]{Department of Civil Engineering, University of Texas at Arlington, Arlington, TX 76019, USA}
\address[Chungbuk]{School of Civil Engineering, Chungbuk National University, 1 Chungdae-ro, Seowon-gu, Cheongju, Chungbuk 28644, South Korea}
\address[Umich]{Department of Civil and Environmental Engineering, University of Michigan, Ann Arbor, MI 48109, USA}

\begin{abstract}

Regional hydrodynamic simulations resolve hurricane-driven coastal flooding but are expensive to repeat for large ensembles of storms. This study develops an emulator for predicting how water levels evolve across a coastal community during severe hurricanes, using efficiently generated training data. Generalized stratified sampling uses peak wind speed at a reference location as an inexpensive indicator of storm-surge potential, directing hydrodynamic simulations toward hurricanes likely to produce high community water levels. The emulator couples a convolutional autoencoder with a convolutional gated recurrent network that predicts the evolution of water-level features from the storm-center trajectory and local wind conditions. These features retain their spatial organization in a latent space learned by the autoencoder, allowing a narrower storm-input projection, and the pretrained decoder maps them back to full-resolution water-level fields. For a residential community on Marco Island, Florida, the framework was evaluated using hurricanes selected for their potential to produce severe coastal flooding. In a local comparison across storms unseen during training, the correlation between predicted and simulated peak water levels reached 0.9935. In batch evaluation, the trained emulator generated an 18-hour sequence of high-resolution water-level maps in an average of 0.17 seconds, compared with approximately seven hours for a regional hydrodynamic simulation, enabling rapid evaluation of thousands of additional hurricane scenarios for applications including flood risk analysis and engineering decision-making.

\end{abstract}



\end{frontmatter}


\section{Introduction}
\label{Sec:intro}

Hurricane-driven coastal flooding can damage infrastructure, disrupt communities, and hinder emergency response. Its spatial and temporal evolution depends on storm intensity, size, translation speed, and track, together with coastal geometry and topography \citep{irish2008influence,rego2009importance,lin2012physically}. Characterizing this evolution is important for coastal protection, evacuation planning, and flood-risk assessment \citep{lin2010risk}. Hydrodynamic models resolve the processes governing storm surge and inundation \citep{resio2008modeling}, but their computational cost can restrict repeated evaluations across uncertain hurricane scenarios \citep{kim2015time,jia2016surrogate,kyprioti2021probabilistic}. Data-driven emulators offer a complementary approach by learning mappings from storm descriptors or environmental forcing to simulated flood responses, enabling rapid evaluation after training \citep{qin2023review,kyprioti2021storm}. Their usefulness depends on both predictive accuracy and the range of conditions represented in the training data.

A substantial body of coastal emulation research addresses peak responses. Approaches include response surfaces \citep{taflanidis2013rapid}, support vector machines \citep{hashemi2016efficient}, Gaussian process (GP) regression \citep{jia2013kriging,zhang2018advances,jung2024regional,irwin2025emulation}, and neural networks \citep{lee2021rapid,ayyad2022artificial,pachev2023framework,jiang2024surge}. Hybrid models also combine nonlinear representations with regression for regional wave and storm-surge assessment \citep{naeini2024novel}. Comparisons of surrogate approaches show the importance of evaluating accuracy for the intended application \citep{al2020application,fraehr2024assessment}. Peak predictions support hazard mapping, but do not describe flood arrival, duration, or recession. Predicting the evolution of water levels over a prescribed time window therefore requires models that capture temporal dependence as well as spatial variation.

Spatiotemporal emulators have been developed using GP formulations and reduced representations for inland flooding and coastal storm surge \citep{donnelly2022gaussian,kyprioti2023spatio,jung2025advances}. Linear projections provide tractable representations, while nonlinear autoencoders offer an alternative for learning spatial features \citep{lee2020model}. In a rainfall-driven inundation application, \citet{kao2021fusing} combined a stacked autoencoder with recurrent prediction over a domain containing more than one hundred thousand grid cells. For coastal storm surge, \citet{adeli2023advanced} developed a convolutional recurrent sequence-to-sequence emulator, and \citet{saviz2025advancing} coupled a convolutional autoencoder with hierarchical neural networks to predict surge histories. These studies establish important precedents for combining learned representations with temporal prediction; their forecast horizons, forcing inputs, and spatial outputs differ and should be considered when comparing performance. Across these and related spatiotemporal models, the available inputs and the spatial detail required of the predictions vary with the engineering application. Recurrent architectures, including long short-term memory (LSTM) and gated recurrent unit (GRU) networks, provide a means of representing temporal dependence. LSTM networks have been applied to storm-surge forecasting \citep{bai2022accurate,giaremis2024storm}, and recent coastal inundation studies have combined spatial and temporal learning \citep{bian2025deep,wang2026hybrid}. For example, \citet{shahabi2024deep} used gridded winds and astronomical tides to predict water-level histories at Chesapeake Bay gauges, whereas \citet{wang2026hybrid} used rainfall, tides, and spatial descriptors in a convolutional LSTM model for high-resolution flooding in Norfolk, Virginia, USA. Graph-based models likewise address tasks ranging from coastal water-level forecasting, flood prediction, and bias correction at gauges \citep{jiang2024advancing,kazadi2024floodgnn,nader2026stormnet} to dike-breach flooding on irregular meshes and peak storm surge over large domains \citep{bentivoglio2025multiscale,movaghar2026scalable}. Other approaches include neural operators for inundation and shallow-water dynamics \citep{sun2023rapid,rivera2025neural} and transformer-based transfer learning for flood forecasting in data-sparse basins \citep{xu2023deep}. For a prescribed hurricane, the engineering interest here is in where and when high water levels develop across a coastal community, which requires predictions that resolve the evolving water-level field on a fine spatial grid.

Developing an emulator for severe hurricanes also requires careful selection of the storms represented in training. Each regional hydrodynamic simulation supplies a sequence of reference water-level fields across the community for a single hurricane. Existing coastal hazard databases can provide training simulations when their spatial coverage and storm populations are suitable for the application. When new simulations are required, drawing hurricanes from the full modeled population may yield few examples in a severe wind-intensity range of interest. An emulator intended for that range needs training data that capture differences in track, size, and local wind conditions among the storms that fall within it. The spatial resolution of the response poses a second challenge. At each output time, a small set of storm descriptors must be related to water levels at tens of thousands of grid points. A dense projection onto the full grid can require many trainable parameters, and a similar cost can arise when dense layers are applied to flattened spatial features. The choice of training storms and the spatial representation of their responses therefore both bear on the feasibility of rapid, community-scale emulation.

This work brings generalized stratified sampling (GSS) \citep{arunachalam2023generalized} and spatially structured recurrent prediction together to address these two challenges. To focus the training simulations on hurricanes likely to produce high water levels within the community, GSS uses peak wind speed at a reference location as its stratification variable because it provides an inexpensive indicator of storm-surge potential. To predict how water levels evolve across the community grid for additional hurricanes in the selected intensity range, the proposed emulator couples a convolutional autoencoder with a convolutional gated recurrent network. Its distinguishing feature is that the learned water-level features retain their spatial arrangement in a reduced space. This allows the storm inputs to drive the evolution of those features with a smaller input projection, while the decoder recovers the full community water-level field without a dense mapping of flattened flood features. A case study on Marco Island, Florida, USA, examines how accurately and efficiently this framework reproduces the evolution of water levels across the community for previously unseen hurricanes within the selected intensity range.


\section{Problem Statement}
\label{Sec:prob_set}

Consider a coastal community exposed to a population of hurricanes that vary in track, intensity, and size. Of particular interest are storms in the upper tail of the hurricane intensity distribution because of their potential to produce high water levels within the community. For each prescribed hurricane, the storm track, intensity, and size govern the spatial and temporal variation of the horizontal wind field $\mathbf{W}(\mathbf{s},t)\in\mathbb{R}^2$ and the sea-level pressure field $P(\mathbf{s},t)\in\mathbb{R}$, where $\mathbf{s}$ denotes location within the regional hydrodynamic domain $\mathcal{D}$ and $t$ denotes time. Together, these fields provide the atmospheric forcing that drives the water-level response within the community. The quantity of interest is the free-surface elevation relative to a specified vertical datum within the community subregion $\widetilde{\mathcal{D}}\subset\mathcal{D}$. On the community grid, this elevation is represented by the field $\boldsymbol{\eta}(t)\in\mathbb{R}^{n_1\times n_2}$, where $n_1$ and $n_2$ denote the numbers of grid points along the two spatial axes.

For prescribed topography, hydrodynamic model parameters, and initial and boundary conditions, the water-level field within the community at time $t$ depends on the wind and pressure forcing over $\mathcal{D}$ from the initial time through $t$. The response sought for each hurricane is a sequence of community water-level fields at $N$ prescribed times $\boldsymbol{T}=\{t_1,\ldots,t_N\}$, where $t_1$ denotes the initial time. At the $j$th of these times, the relation between the regional forcing and the community response is given by:
\begin{equation}
\boldsymbol{\eta}(t_j)=\mathcal{M}\!\left[
\left\{\mathbf{W}(\mathbf{s},\tau),P(\mathbf{s},\tau)\right\}_{\mathbf{s}\in\mathcal{D},\,t_1\leq\tau\leq t_j}
\right], \qquad j=1,\ldots,N
\label{eq:water_level_forcing}
\end{equation}
where $\mathcal{M}$ denotes the hydrodynamic operator that maps the regional forcing to the free-surface elevation field on the community grid, and $\tau$ denotes time within the forcing interval.

A single regional simulation thus provides a reference sequence of community water-level fields $\{\boldsymbol{\eta}(t_j)\}_{j=1}^{N}$ for one hurricane. Developing an emulator for a selected severe wind-intensity range requires a collection of such sequences from storms that represent the variation in track, size, and intensity within that range. If hurricanes are drawn at random from the full modeled population and a regional simulation is run for each one, only a small fraction of these costly simulations will correspond to storms in the range of interest. The problem of interest is therefore to generate such a training ensemble efficiently and use it to develop an emulator that can rapidly predict the evolution of community water levels for any additional hurricanes within the intensity range of interest, with potential applications in flood risk analysis, engineering decision support, and real-time flood prediction using forecast storm inputs.


\section{Proposed Framework}
\label{Sec:framework}

\subsection{Dataset Generation}
\label{subSec:dataset}

\subsubsection{Preamble}
\label{subsubSec:dataset_preamble}

A central question in constructing a dataset for severe hurricane-driven flooding is how to identify storms likely to produce high water levels within the community before incurring the cost of a regional hydrodynamic simulation. Direct sampling from the hurricane population would devote only a small fraction of the hydrodynamic simulations to such storms. To address this problem, the framework proposed in this work adopts the GSS approach of \citet{arunachalam2023generalized}, using peak wind speed at a reference location chosen to represent wind conditions in the community as the basis for storm selection. This choice draws on the physical relationship between hurricane winds and storm surge while taking advantage of the comparatively low cost of evaluating local wind speeds with a parametric hurricane model. In Phase I of GSS, the thresholds obtained in estimating the exceedance distribution of peak wind speed serve as the boundaries of the hurricane-intensity strata. Adopting these boundaries allows hurricane realizations generated in Phase I to be retained within the stratum of interest and used in Phase II of GSS to drive the hydrodynamic model $\mathcal{M}$. In this way, the available hydrodynamic simulations are concentrated on the severe hurricane scenarios for which the emulator is intended to reproduce community water levels.

\subsubsection{Parametric Representation of Hurricane Scenarios}
\label{subsubSec:parametric_hurricane_scenarios}

The proposed framework uses a parametric hurricane model both to characterize storms for sampling and to specify the atmospheric forcing for the hydrodynamic simulations. Each draw from the prescribed joint distribution of hurricane parameters defines a storm realization. The hurricane model relates these parameters to the trajectory of the storm center and to the evolution of storm characteristics such as intensity and size. Given this evolving storm description, wind-field and pressure models provide the horizontal wind vector $\mathbf{W}(\mathbf{s},t)$ and sea-level pressure $P(\mathbf{s},t)$ at any location $\mathbf{s}$ in the regional domain $\mathcal{D}$ and time $t$ during the event. The particular formulations can be chosen to suit the application. For example, the hurricane model adopted for the case study of this work draws on the formulations of \citet{vickery2000simulation,vickery2009risk} and uses the wind-field model of \citet{jakobsen2004comparison} and the radial pressure profile of \citet{holland1980analytic}.

A fixed reference location chosen to represent wind conditions in the community provides a common basis for describing the passage of each storm. Relative to this location, the storm track gives the eastward and northward coordinates of the storm center, $x_c(t)$ and $y_c(t)$, while the wind field evaluated at the location gives the local wind speed $V_{\mathrm{ref}}(t)$ and direction $\beta_{\mathrm{ref}}(t)$. Together, these four time histories describe the evolving hurricane for the emulator in Sec.~\ref{subSec:setup}. For storm selection, the quantity of interest is the peak of the same wind-speed time history over the prescribed output times $\boldsymbol{T}$:
\begin{equation}
V^*_{\mathrm{ref}}=\max_{t\in\boldsymbol{T}} V_{\mathrm{ref}}(t)
\label{eq:Uhat_def}
\end{equation}
Evaluating $V^*_{\mathrm{ref}}$ requires wind-field calculations only at the reference location. Each peak value remains associated with the hurricane realization that produced it, so a storm selected on the basis of its local wind intensity can subsequently supply the full regional wind and pressure fields required by the hydrodynamic model.

\subsubsection{Generalized Stratified Sampling of Hurricane Scenarios}
\label{subsubSec:gss_hurricane_scenarios}

The peak wind speed $V^*_{\mathrm{ref}}$ in Eq.~\eqref{eq:Uhat_def} depends on the hurricane parameters through the storm trajectory and the wind-field model, so its distribution is generally unknown in advance. Following the GSS formulation of \citet{arunachalam2023generalized}, the proposed framework uses Phase I sampling to estimate this distribution and to obtain hurricane realizations in the intensity ranges of interest for Phase II sampling. To resolve the upper tail efficiently, Phase I sampling employs subset simulation \citep{au2001estimation}. An initial sample from the joint distribution of the hurricane parameters provides a set of storms for which $V^*_{\mathrm{ref}}$ is evaluated. For a prescribed conditional exceedance probability $p\in(0,1)$, the empirical $(1-p)$ quantile of these peak wind speeds defines the first threshold. The storms exceeding this threshold supply the seeds for sampling the hurricane population conditional on its exceedance. Applying the same quantile rule within each successive conditional sample yields a sequence of wind-speed thresholds at progressively smaller exceedance probabilities. The resulting estimate of the exceedance curve is thus accompanied by the hurricane realizations from which it was constructed.

To take advantage of these realizations in Phase II sampling, the wind-speed thresholds obtained in Phase I sampling are adopted as the boundaries of the GSS strata. Let $\Omega$ denote the sample space of the hurricane population and let $\mathbb{S}_k$, $k=1,\ldots,N_s$, denote the $N_s$ strata. Together, the strata form a partition in which each hurricane realization belongs to exactly one intensity range:
\begin{equation}
\mathbb{S}_k\cap\mathbb{S}_\ell=\emptyset \quad (k\ne\ell),
\qquad
\bigcup_{k=1}^{N_s}\mathbb{S}_k=\Omega
\label{eq:strata}
\end{equation}
For $N_s\geq 2$, the first $N_s-1$ strata have finite upper wind-speed thresholds $v^U_{\mathrm{ref},k}$. The first interval begins at zero, and the upper threshold of each bounded interval defines the lower threshold of the next, so that $v^L_{\mathrm{ref},k}=v^U_{\mathrm{ref},k-1}$ for $k=2,\ldots,N_s$. In terms of the peak reference wind speed, the strata are therefore defined by:
\begin{equation}
\mathbb{S}_k=
\begin{cases}
\{0\leq V^*_{\mathrm{ref}}\leq v^U_{\mathrm{ref},1}\},
    & k=1\\
\{v^L_{\mathrm{ref},k}<V^*_{\mathrm{ref}}\leq v^U_{\mathrm{ref},k}\},
    & 2\leq k<N_s\\
\{V^*_{\mathrm{ref}}>v^L_{\mathrm{ref},N_s}\},
    & k=N_s
\end{cases}
\label{eq: gss}
\end{equation}
The same construction gives the probability that a hurricane falls within each intensity range. Let $\mathbb{P}$ denote probability under the hurricane model, let $F_1=\Omega$, and define $F_k=\{V^*_{\mathrm{ref}}>v^L_{\mathrm{ref},k}\}$ for $k=2,\ldots,N_s$. For each bounded stratum, $\mathbb{S}_k=F_k\setminus F_{k+1}$, so its probability is the difference between two successive exceedance probabilities. The final stratum comprises the remaining tail, $\mathbb{S}_{N_s}=F_{N_s}$. Since $\mathbb{P}(F_1)=1$ and each threshold targets the same conditional probability $\mathbb{P}(F_{k+1}\mid F_k)\approx p$, the stratum probabilities and their Phase I sampling estimates are:
\begin{equation}
\begin{aligned}
\mathbb{P}(\mathbb{S}_k)
&=
\begin{cases}
\mathbb{P}(F_k)-\mathbb{P}(F_{k+1}), & 1\leq k<N_s\\
\mathbb{P}(F_{N_s}), & k=N_s
\end{cases}\\[2pt]
&\approx
\begin{cases}
p^{k-1}(1-p), & 1\leq k<N_s\\
p^{N_s-1}, & k=N_s
\end{cases}
\end{aligned}
\label{eq:strata_prob}
\end{equation}

Phase II sampling of GSS uses the stratum of interest to direct the allocation of hydrodynamic simulations. The choice of boundaries in Eq.~\eqref{eq: gss} makes it possible to draw on the storms already available from Phase I sampling. For a bounded stratum $\mathbb{S}_k$, retaining the storms in the sample at level $F_k$ whose peak wind speeds do not exceed $v^U_{\mathrm{ref},k}$ gives the subset belonging to that stratum. For the uppermost stratum, the entire sample at level $F_{N_s}$ satisfies the selection criterion. Each retained storm carries its full set of hurricane parameters and can therefore be used directly for hydrodynamic simulation or as a seed for additional sampling within the selected interval \citep{arunachalam2023generalized}.

For the case study of this work, the hydrodynamic simulations are concentrated in one severe-wind stratum. For each selected realization, the regional wind and pressure fields drive the hydrodynamic model $\mathcal{M}$ in Eq.~\eqref{eq:water_level_forcing}. The resulting sequence of community water-level fields and the storm time histories derived from that same realization form one input--output pair for emulator development.


\subsection{Emulation Setup}
\label{subSec:setup}

\subsubsection{Preamble}
\label{subsubSec:emulation_preamble}

The dataset constructed in Sec.~\ref{subSec:dataset} pairs each hurricane scenario with the corresponding sequence of water-level fields across the community. The objective of the proposed emulator is to reproduce this sequence for a prescribed storm at a computational cost suitable for evaluating large ensembles. The approach exploits two characteristics of the hydrodynamic response: the spatial dependence of water levels across the community and their temporal dependence on the passage of the hurricane. A convolutional autoencoder learns to represent each water-level field as a set of spatial features in a reduced space. These features then serve as the prediction targets for a recurrent model that relates their evolution to the prescribed storm inputs. Decoding the predicted features at successive times recovers the evolution of water levels on the community grid.

\subsubsection{Emulator Inputs and Outputs}
\label{subsubSec:emulator_inputs_outputs}

Hurricanes in the same wind-intensity stratum can follow different tracks and produce different water-level responses within the community. For example, two storms with comparable peak wind speeds at the reference location may pass on opposite sides of the community or differ in the duration of strong local winds. To represent these differences, the proposed emulator uses the four storm time histories introduced in Sec.~\ref{subsubSec:parametric_hurricane_scenarios}. At each output time $t$, the wind speed, wind direction, and two storm-center coordinates form the input vector:
\begin{equation}
\boldsymbol{\theta}(t)
=
\big[V_{\mathrm{ref}}(t),\beta_{\mathrm{ref}}(t),x_c(t),y_c(t)\big]^{\mathsf{T}},
\qquad t\in\boldsymbol{T}
\label{eq:theta_def_framework}
\end{equation}
where $\mathsf{T}$ denotes transposition. At the reference location, $\beta_{\mathrm{ref}}(t)$ is the bearing from which the wind blows, measured clockwise from north. The coordinates $x_c(t)$ and $y_c(t)$ give the eastward and northward displacements, respectively, of the storm center from that same location. For each hurricane, the input sequence $\{\boldsymbol{\theta}(t_j)\}_{j=1}^{N}$ is paired with the sequence of reference water-level fields $\{\boldsymbol{\eta}(t_j)\}_{j=1}^{N}$ extracted from the regional hydrodynamic simulation. The response to be learned is spatial as well as temporal. At each $t_j$, the target is an entire field on the $n_1\times n_2$ community grid, and its evolution reflects the passage of the storm up to that time. The framework therefore learns a spatial representation of the reference fields that can subsequently be predicted from successive hurricane inputs.

\subsubsection{Spatial Representation of Water-Level Fields}
\label{subsubSec:spatial_water_level_fields}

\begin{figure*}
  \centering
  \includegraphics[scale=0.35]{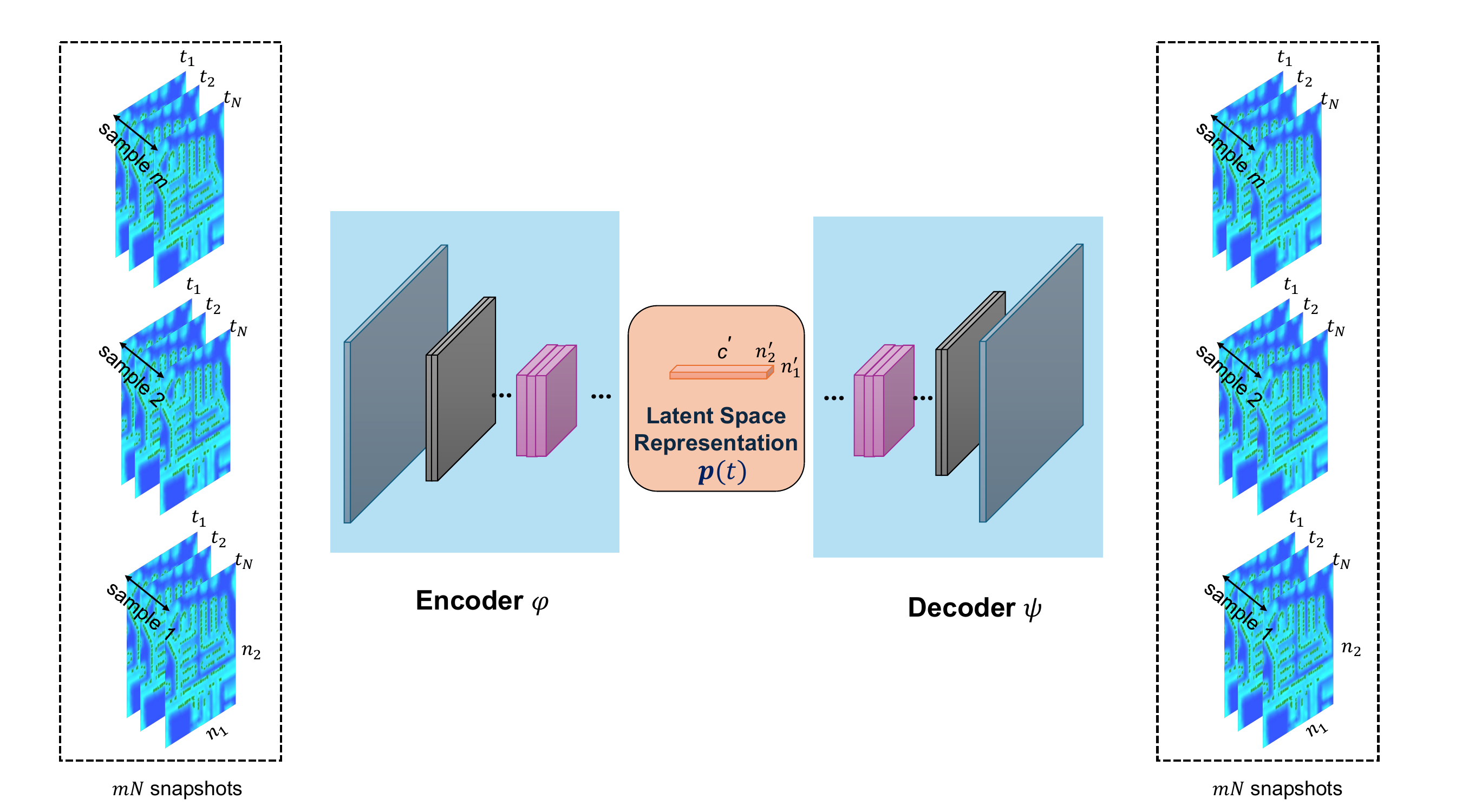}
  \caption{Convolutional autoencoder that represents a community water-level field as spatially organized feature maps in a reduced space and reconstructs the field at its original resolution.}
  \label{fig: CAE}
\end{figure*}

The spatial representation must retain enough information to reconstruct the water-level distribution across the community while providing features suitable for recurrent prediction. Nonlinear autoencoders offer a means of learning such representations directly from simulated fields \citep{lee2020model}. The proposed framework adopts a convolutional autoencoder (CAE), illustrated in Fig.~\ref{fig: CAE}, whose encoder $\phi$ and decoder $\psi$ are trained together to reconstruct individual water-level snapshots. With an overbar denoting a normalized quantity, the encoder maps a snapshot $\overline{\boldsymbol{\eta}}(t_j)$ to a latent feature tensor $\boldsymbol{p}(t_j)=\phi(\overline{\boldsymbol{\eta}}(t_j))$. The decoder then maps these features back to the community grid to give the reconstruction $\overline{\boldsymbol{\eta}}^{\mathrm{rec}}(t_j)=\psi(\boldsymbol{p}(t_j))$.

Within the encoder, strided convolutions extract features from neighboring locations in each water-level field while progressively reducing the number of rows and columns. The encoder thus represents a snapshot of size $1\times n_1\times n_2$ in a reduced space as $c'$ feature maps, each of size $n_1'\times n_2'$. The recurrent model retains the spatial arrangement of the features within each map by operating directly on the resulting $c'\times n_1'\times n_2'$ tensor. The decoder then uses transposed convolutions to reconstruct the water-level field on the original community grid. In the case study, for example, the encoder maps a $1\times256\times256$ snapshot to a $128\times32\times32$ tensor. The 128 channels increase the total number of scalar entries, while the recurrent convolutions operate over the $32\times32$ spatial positions of the feature maps. Using the tensor directly also avoids the trainable dense mappings used in architectures that pass flattened flood features through fully connected (FC) layers \citep{saviz2025advancing}.

The encoder and decoder are fitted using the $N$ water-level snapshots from each of the $m$ fitting hurricanes. Their parameters are selected to minimize the mean squared error (MSE) between the reference and reconstructed fields, averaged over storms, output times, and community grid points:
\begin{equation}
\mathcal{L}_c
=
\frac{1}{mNn_1n_2}
\sum_{i=1}^{m}\sum_{j=1}^{N}
\left\|
\overline{\boldsymbol{\eta}}_i(t_j)
-
\overline{\boldsymbol{\eta}}^{\mathrm{rec}}_i(t_j)
\right\|_F^2
\label{eq: cae loss}
\end{equation}
where $\mathcal{L}_c$ is the reconstruction loss, $i$ indexes the fitting hurricanes, and $\|\cdot\|_F$ denotes the Frobenius norm. Once the CAE has been fitted, applying the same encoder to successive reference fields gives a sequence of spatial feature tensors for each hurricane. These sequences provide the targets for recurrent prediction.

\subsubsection{Recurrent Prediction of Spatial Features}
\label{subsubSec:recurrent_spatial_features}

For a new hurricane scenario, the storm trajectory and local wind conditions are prescribed, while the spatial features of the resulting water-level fields must be predicted. The recurrent model learns this relationship by processing the hurricane inputs in temporal order and carrying information from earlier inputs forward in a hidden state. To couple the four storm descriptors to the spatial representation learned by the CAE, a series of FC layers projects the normalized input vector $\overline{\boldsymbol{\theta}}(t_j)$ to $n_1'n_2'$ values. Reshaping these values yields a single feature map $x_j\in\mathbb{R}^{1\times n_1'\times n_2'}$ that represents the storm input at time $t_j$ in the reduced space.

\begin{figure*}[hptb]
  \centering
  \includegraphics[scale=0.5]{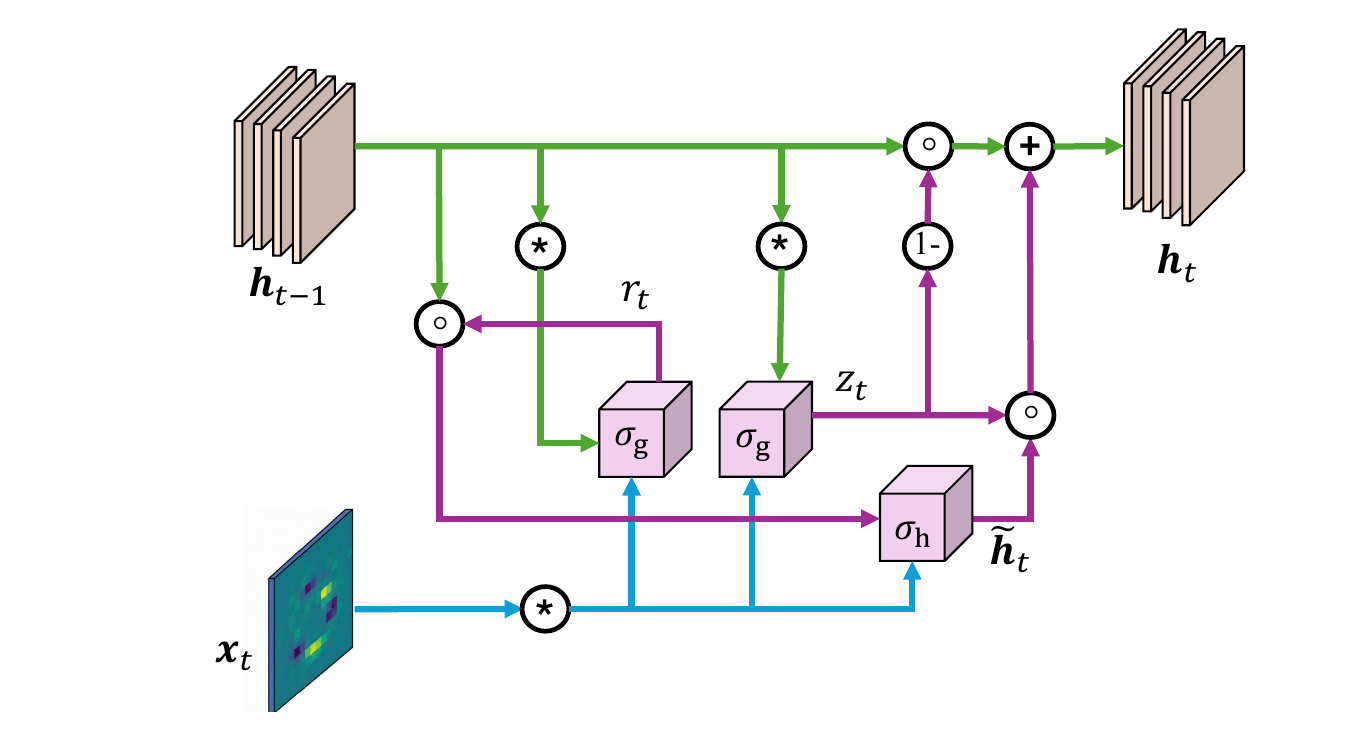}
  \caption{ConvGRU cell showing the reset and update gates. The update gate weights the candidate state by $z_j$ and the retained state by $1-z_j$, as expressed in Eq.~\eqref{eq:convgru}.}
  \label{fig: convgru}
\end{figure*}

A convolutional gated recurrent unit (ConvGRU) combines $x_j$ with the hidden state $h_{j-1}$ from the preceding output time. The recurrent update applies the same convolutional kernels at each position in the feature maps to combine information from neighboring positions \citep{ballas2016delving}. Starting from an initial hidden state for each storm, the update at time $t_j$ takes the form illustrated in Fig.~\ref{fig: convgru}:
\begin{equation}
\begin{aligned}
z_j &= \sigma_g\!\left(W_z\star x_j+U_z\star h_{j-1}+b_z\right)\\
r_j &= \sigma_g\!\left(W_r\star x_j+U_r\star h_{j-1}+b_r\right)\\
\widetilde{h}_j
    &= \sigma_h\!\left(W_h\star x_j
       +U_h\star(r_j\circ h_{j-1})+b_h\right)\\
h_j &= (1-z_j)\circ h_{j-1}+z_j\circ\widetilde{h}_j
\end{aligned}
\label{eq:convgru}
\end{equation}
where $z_j$ and $r_j$ are the update and reset gates, $\widetilde{h}_j$ is the candidate hidden state, $h_j$ is the updated hidden state, the $W$ and $U$ terms are the input and recurrent convolutional kernels, respectively, the $b$ terms are biases, $\star$ denotes convolution, $\circ$ denotes elementwise multiplication, and $\sigma_g$ and $\sigma_h$ are the gate and candidate-state activation functions, conventionally the sigmoid and hyperbolic tangent, respectively. The reset gate controls how much of the previous state enters the candidate calculation. The update gate then determines, at each location and channel, how much of that candidate is incorporated into the state carried forward. In this way, the features predicted at $t_j$ depend on the preceding storm inputs as well as the current position and local wind conditions.

\begin{figure*}[h!]
  \centering
  \begin{adjustbox}{max width=\linewidth}
    \includegraphics[scale=0.45, trim={0pt 40pt 0pt 0pt}]{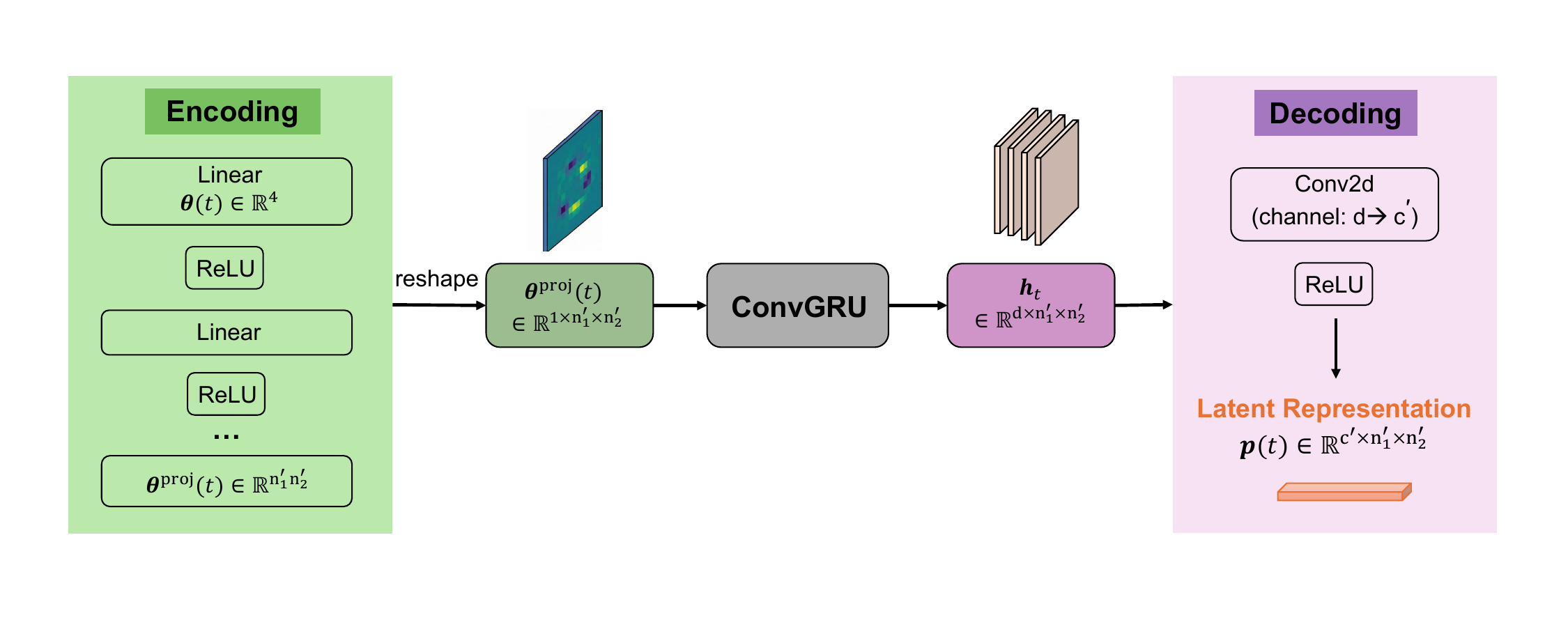}
  \end{adjustbox}
  \caption{Prediction of spatial water-level features from hurricane inputs. At each output time, the projected storm descriptors and the preceding hidden state determine the updated state from which the latent features are predicted.}
  \label{fig: spatem pred}
\end{figure*}

The hidden state $h_j\in\mathbb{R}^{d\times n_1'\times n_2'}$, with $d$ hidden channels, summarizes the storm inputs in spatially organized feature maps. A convolutional output layer with a rectified linear unit (ReLU) activation maps this state to the $c'$ channels required by the CAE decoder. As shown in Fig.~\ref{fig: spatem pred}, the input projection, recurrent update, and output convolution together predict a feature tensor with the same spatial and channel dimensions as the encoded reference field. For training, the encoded features are normalized separately from the water levels. Denoting the normalized reference and predicted tensors by $\overline{\boldsymbol{p}}(t_j)$ and $\overline{\boldsymbol{p}}^{\mathrm{pred}}(t_j)$, respectively, the latent prediction loss for one hurricane is:
\begin{equation}
\mathcal{L}_p
=
\frac{1}{N c'n_1'n_2'}
\sum_{j=1}^{N}
\left\|
\overline{\boldsymbol{p}}(t_j)
-
\overline{\boldsymbol{p}}^{\mathrm{pred}}(t_j)
\right\|_F^2
\label{eq: gru loss}
\end{equation}
where $\mathcal{L}_p$ is the MSE for that hurricane, averaged over all output times, feature channels, and spatial positions within each feature map. Averaging this loss over the fitting hurricanes gives the training objective for the recurrent model. Reversing the latent normalization returns the predicted features to the scale expected by the pretrained decoder.

\subsubsection{Emulator Training and Application}
\label{subsubSec:emulator_training_application}

\begin{figure*}[hptb]
  \centering
  \includegraphics[scale=0.4]{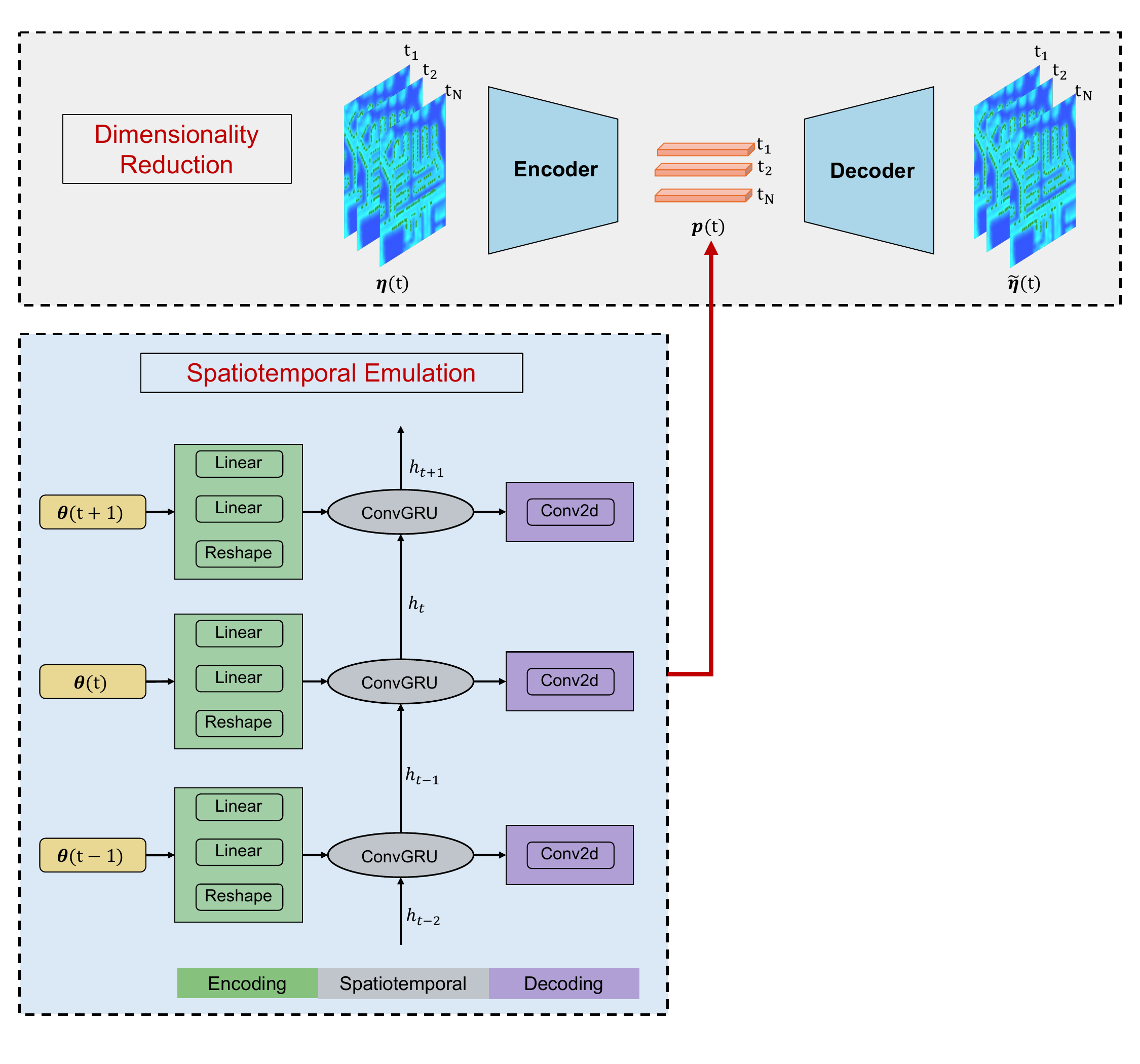}
  \caption{Two-stage training of the community water-level emulator. The autoencoder learns a spatial representation from reference water-level fields, and the recurrent model learns to predict the encoded feature sequences from the corresponding hurricane inputs.}
  \label{fig: framework}
\end{figure*}

Figure~\ref{fig: framework} brings the spatial and recurrent components together in the two-stage training procedure. In the first stage, the CAE is fitted to individual reference snapshots using the reconstruction loss in Eq.~\eqref{eq: cae loss}. Its encoder establishes the spatial features to be predicted, and its decoder establishes how those features map back to community water levels. Both are then held fixed. In the second stage, the encoded snapshots are arranged in temporal order for each fitting hurricane and paired with that storm's input sequence. Minimizing the
latent prediction loss in Eq.~\eqref{eq: gru loss} fits the FC input projection, ConvGRU, and convolutional output layer to these paired sequences. Holding the CAE fixed gives the recurrent model a consistent feature representation across storms and output times.

After training, predictive accuracy is assessed on held-out hurricanes by decoding the predicted feature sequences, reversing the water-level normalization, and comparing the resulting fields in physical units with the corresponding hydrodynamic solutions. For subsequent scenarios within the selected stratum, the four prescribed storm time histories supply all inputs required for emulation. At each output time, the recurrent model predicts the spatial features, the latent scaling is reversed, and the pretrained decoder reconstructs the field on the community grid. Reversing the response scaling then gives the free-surface elevation in physical units. The resulting sequence provides the evolution of water levels across the community for the prescribed hurricane, enabling repeated scenario evaluations after the initial investment in hydrodynamic simulation and model training.


\section{Case Study}
\label{Sec:case}

\subsection{Community Description and Reference Hydrodynamic Model}
\label{SubSec:site_des}

\begin{figure*}[hptb]
  \centering
  \begin{adjustbox}{max width=\linewidth}
    \includegraphics[scale=0.6]{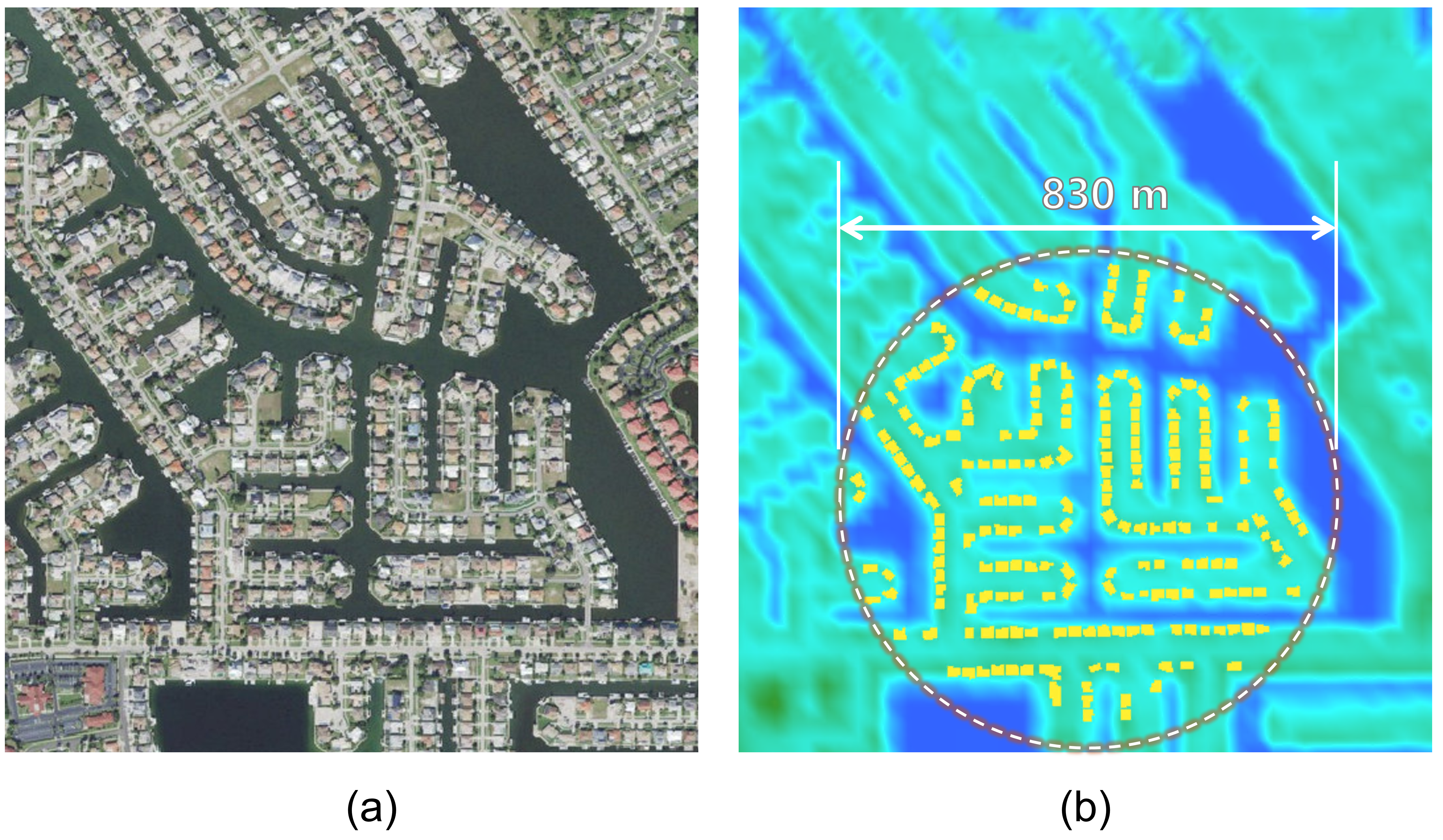}
  \end{adjustbox}
  \caption{Marco Island community and its representation in the hydrodynamic model: (a) Aerial view of the residential development and canal network; and (b) Model terrain showing the 217 building footprints highlighted in yellow within a circle 830~m in diameter.}
  \label{fig:site}
\end{figure*}

The proposed framework is applied to a residential community on Marco Island in southwest Florida, USA. The community lies approximately 1.2~km inland from the open coast and is characterized by canals interspersed with a low-rise residential development, as shown in Fig.~\ref{fig:site}(a). For each prescribed hurricane, the wind and pressure fields drive the hydrodynamic model over a regional domain $\mathcal{D}$ that includes the coastal waters around Marco Island and low-lying coastal land subject to inundation. Within $\mathcal{D}$, the rectangular subregion $\widetilde{\mathcal{D}}$ encompasses the residential community for which free-surface elevations are extracted from the regional solution. This case-study implementation of the operator $\mathcal{M}$ in Eq.~\eqref{eq:water_level_forcing} is adapted from the Hurricane Irma model of \citet{nelson2026habitability}, who evaluated the regional model against water levels at three National Oceanic and Atmospheric Administration (NOAA) tide stations and five United States Geological Survey storm-tide sensors, together with wave observations at National Data Buoy Center buoy 42097. For the present application, the regional model was retained and the computational mesh and terrain representation were refined around Marco Island.

The regional domain extends from $84.214^\circ\mathrm{W}$ to $78.914^\circ\mathrm{W}$ and from $22.744^\circ\mathrm{N}$ to $30.944^\circ\mathrm{N}$. The regional mesh comprises approximately 270,000 computational cells, with a local mesh spacing of approximately 5~m within the community. Within this mesh, $\widetilde{\mathcal{D}}$ extends from $81.7293^\circ\mathrm{W}$ to $81.7178^\circ\mathrm{W}$ and from $25.9354^\circ\mathrm{N}$ to $25.9469^\circ\mathrm{N}$, covering approximately 1.16~km east--west and 1.28~km north--south. Regional terrain and bathymetry were inherited from two sources: the NOAA National Centers for Environmental Information Digital Elevation Model Global Mosaic at 1--3~arcsec spacing and the General Bathymetric Chart of the Oceans (GEBCO) 2024 grid at 15~arcsec spacing \citep{noaa2022dem,gebco2024grid}. Around Marco Island, these data were supplemented with Volume~3 of NOAA's 2023 Coastal Relief Model, downloaded in April 2025 at 1~arcsec spacing, equivalent to approximately 30~m locally \citep{noaa2023crm3}. The local terrain data use World Geodetic System 1984 horizontal coordinates and elevations referenced to the Earth Gravitational Model 2008 geoid, which was treated as an approximation to mean sea level (MSL). The GEBCO elevations are nominally referenced to MSL.

Local refinement of the mesh also allowed building obstructions to be incorporated into the terrain. Within a circle 830~m in diameter, 217 building footprints were identified from the Microsoft building-footprint dataset using source imagery dated 2019--2020 \citep{MicrosoftBuildingFootprints}. Within each footprint, the model bed was set to an absolute elevation of 5~m above MSL, approximately 3~m above the original local terrain on average. Figure~\ref{fig:site}(b) shows the resulting distribution of obstructions. Land roughness was assigned by mapping the 2019 National Land Cover Database classes to the corresponding minimum Manning coefficients in the HEC-RAS 2D User's Manual \citep{dewitz2021nlcd,hec2021hecras}. The default ocean Manning coefficient was 0.025.

The reference simulations used the Delft3D Flexible Mesh (FM) Suite, version 2021.03, with D-Flow FM kernel 1.2.110.67911 and WAVE component 3.08.00.67911. The Deltares Integrated Model Runner coupled the depth-averaged flow solution to the nonstationary Simulating WAves Nearshore (SWAN) model. Wave calculations were performed every 10~min using the model bed elevations, water levels, depth-averaged currents, and wind fields. In D-Flow FM, the wind-drag coefficient followed a linear Smith--Banke relation \citep{smith1975variation}, ranging from 0.00063 at a wind speed of 0~m/s to 0.00723 at 100~m/s. The flow solver used a maximum Courant number of 0.7 and a wetting and drying depth threshold of 0.0001~m. The minimum computational depth in SWAN was 0.05~m.

The case-study dataset comprises 640 synthetic hurricane scenarios selected from a single severe-wind stratum, as described in Sec.~\ref{SubSec:training_dataset}. For each scenario, the regional hydrodynamic model was driven by the wind and pressure fields of the corresponding storm, with the mesh, terrain, bed friction, tidal forcing, and initial conditions held fixed across the ensemble. At the eastern, northern, and western open boundaries, the simulations retained the astronomical tidal forcing of the regional Irma model, derived from the Oregon State University Tidal Inversion Software \citep{egbert2002efficient,nelson2026habitability}. The prescribed constituents were M2, S2, N2, K2, K1, O1, P1, Q1, M4, MS4, and MN4. Their amplitudes and phases were common to all runs, as was the reference and start time of 00:00~UTC on 8~September~2017. Each run used the model's initial-water-level setting of 0~m, with no separate initial-water-level or restart file. Under these common conditions, differences in the simulated community water levels reflect the response to each hurricane's wind and pressure fields over the same tidal sequence.

Each hurricane simulation covered 18~h, with free-surface elevations recorded at 600~s intervals, giving $N=109$ output times including the initial and final times. At each output time, the elevations at the computational cell centers were interpolated onto the uniform $256\times256$ community grid over $\widetilde{\mathcal{D}}$ using natural-neighbor interpolation in MATLAB with boundary extrapolation. The output grid spacing was approximately 4.5~m east--west and 5.0~m north--south. Interpolation was applied across the grid without a dry-cell or building-cell mask, a barrier constraint, or clipping. Building obstructions thus influenced the hydrodynamic solution through the prescribed bed elevations, while interpolation could smooth their boundaries in the exported fields.

The reference field $\boldsymbol{\eta}(t_j)$ used for emulation is the exported free-surface elevation relative to MSL, stored as \texttt{wl\_grid}. The companion variable \texttt{dwl\_grid} records the change in elevation from the initial output time. Across the 640 hurricanes, the reference fields contain no missing values and span approximately 0.3947 to 5.9982~m above MSL, with elevations exceeding 5~m in 23 scenarios. For each hurricane, the 109 fields form the reference sequence paired with that storm's prescribed input time histories for emulator training and evaluation.


\subsection{Parametric Hurricane Model}
\label{SubSec:hurricane}

For each case-study scenario, the parametric hurricane model introduced in Sec.~\ref{subsubSec:parametric_hurricane_scenarios} provides the storm trajectory and the evolving wind and pressure fields that drive the regional hydrodynamic model. The hurricane population is described by six random parameters governing the track, intensity, and size of each storm. Their distributions are based on the hurricane modeling formulations of \citet{vickery1995prediction,vickery2000simulation,vickery2008statistical,vickery2009risk}. Three of these parameters define the track relative to the reference location at $25.94^\circ\mathrm{N}$, $81.71^\circ\mathrm{W}$: the signed distance of closest approach, the heading, and the translation speed. The signed distance is uniformly distributed on $[-250,250]$~km. The heading, measured clockwise from north, is sampled from a normal distribution with mean $-15^\circ$ and standard deviation $54^\circ$, truncated to $[-180^\circ,180^\circ]$. The storm-center translation speed is sampled from a lognormal distribution truncated to $(0,25]$~m/s. Before truncation, the natural logarithm of its numerical value in meters per second has mean 1.768 and standard deviation 0.374. Each storm follows a straight track at its sampled heading and translation speed. The 18~h simulation window is centered on the time of closest approach to the reference location, extending from 9~h before closest approach to 9~h after it.

The remaining parameters describe the initial central-pressure deficit $\Delta P_0$, a storm-specific perturbation to the inland filling rate $\epsilon_f$, and the radius of maximum wind $R_m$. The initial deficit follows a Weibull distribution with scale 35.27~hPa and shape 1.46. With ambient pressure fixed at $P_{\mathrm{amb}}=1013.25$~hPa, the initial central pressure is therefore $P_{\mathrm{amb}}-\Delta P_0$. The filling-rate perturbation is sampled once per storm from a normal distribution with zero mean and standard deviation $0.0093~\mathrm{h}^{-1}$. In the parent hurricane population, the three track parameters, $\Delta P_0$, and $\epsilon_f$ are sampled independently. Storm size is linked to initial intensity by sampling $R_m$ conditionally on $\Delta P_0$ using the relation of \citet{vickery2008statistical,vickery2009risk}:
\begin{equation}
\ln(R_m/\mathrm{km}) \mid \Delta P_0
\sim \mathcal{N}(\mu_R,0.441^2),
\qquad
\mu_R =
3.015-6.291\times10^{-5}(\Delta P_0/\mathrm{hPa})^2
+0.0337\lambda_{\mathrm{ref}}
\label{eq:radius_distribution}
\end{equation}
where $\mathcal{N}$ denotes a normal distribution parameterized by its mean and variance, $\mu_R$ is the conditional mean of the logarithmic radius, and $\lambda_{\mathrm{ref}}=25.94$ is the numerical value of the reference latitude in degrees north. These distributions describe the hurricane population before stratification. Selection on peak wind speed can introduce additional dependence among the parameters of storms within a given stratum.

The initial pressure deficit and the sampled radius together determine the dimensionless Holland pressure-profile shape parameter $B$ \citep{vickery2000simulation}:
\begin{equation}
B =
1.38+0.00184(\Delta P_0/\mathrm{hPa})
-0.00309(R_m/\mathrm{km})
\label{eq:holland_shape}
\end{equation}
Both $R_m$ and $B$ remain fixed over the course of each storm, while the central-pressure deficit evolves as the storm center crosses land. For each inland segment, the filling model of \citet{vickery1995windfield} relates the deficit at time $t$ to its value at landfall:
\begin{equation}
\Delta P(t)
=
\Delta P_{\mathrm{land}}
\exp\!\left[-a(t-t_{\mathrm{land}})\right]
\label{eq:inland_pressure_decay}
\end{equation}
where $\Delta P_{\mathrm{land}}$ is the deficit at the start of the inland segment, $t_{\mathrm{land}}$ is the corresponding time of landfall, and $a$ is the filling coefficient for that segment. With elapsed time expressed in hours, the adopted Atlantic Coast coefficients $a_0$ and $a_1$ give:
\begin{equation}
a=a_0+a_1\Delta P_{\mathrm{land}}+\epsilon_f,
\qquad
a_0=0.038~\mathrm{h}^{-1},
\qquad
a_1=0.00029~\mathrm{h}^{-1}\mathrm{hPa}^{-1}
\label{eq:filling_rate}
\end{equation}
When the storm center returns to water, the deficit attained at the end of the inland segment is held constant. At a subsequent landfall, the elapsed time is reset and the filling coefficient is evaluated using the deficit at the new landfall and the same storm-specific perturbation $\epsilon_f$. The hurricane generator adapts existing simulation routines and uses the \texttt{inpoly2} routine for point-in-polygon calculations \citep{engwirdaInpoly}.

Given the storm-center position and central-pressure deficit at time $t$, the regional sea-level pressure field follows the radial profile of \citet{holland1980analytic}. At radial distance $r$ from the storm center, the pressure is:
\begin{equation}
P(r,t)
=
P_{\mathrm{amb}}
-
\Delta P(t)
\left[
1-\exp\!\left\{-\left(\frac{R_m}{r}\right)^B\right\}
\right],
\qquad r>0
\label{eq:holland_pressure}
\end{equation}
For $B>0$, the pressure approaches $P_{\mathrm{amb}}-\Delta P(t)$ at the storm center and $P_{\mathrm{amb}}$ at large radial distances. The corresponding horizontal wind field $\mathbf{W}(\mathbf{s},t)$ is computed using the model of \citet{jakobsen2004comparison}. Both horizontal wind components are scaled by 0.8 to represent 10~m winds under an over-water exposure assumption, consistent with the surface-to-gradient wind-speed ratio used by \citet{vickery2009risk} in their ocean-mixing calculation.

Evaluating this wind field at the fixed reference location provides the wind-speed and direction time histories for each hurricane under the same exposure assumption. Wind speed at each output time represents a 1-hour mean. The maximum of these speeds, sampled at 600~s intervals over the event, defines $V^*_{\mathrm{ref}}$ for storm selection in Sec.~\ref{SubSec:training_dataset}. For each selected hurricane, the regional wind and pressure fields drive the hydrodynamic model, while the wind speed and direction at the reference location, together with the eastward and northward storm-center coordinates, form the four input time histories supplied to the emulator in Eq.~\eqref{eq:theta_def_framework}.


\subsection{Training Dataset Construction}
\label{SubSec:training_dataset}

\begin{figure*}
  \centering
  \begin{adjustbox}{max width=\linewidth}
    \includegraphics[scale=0.5]{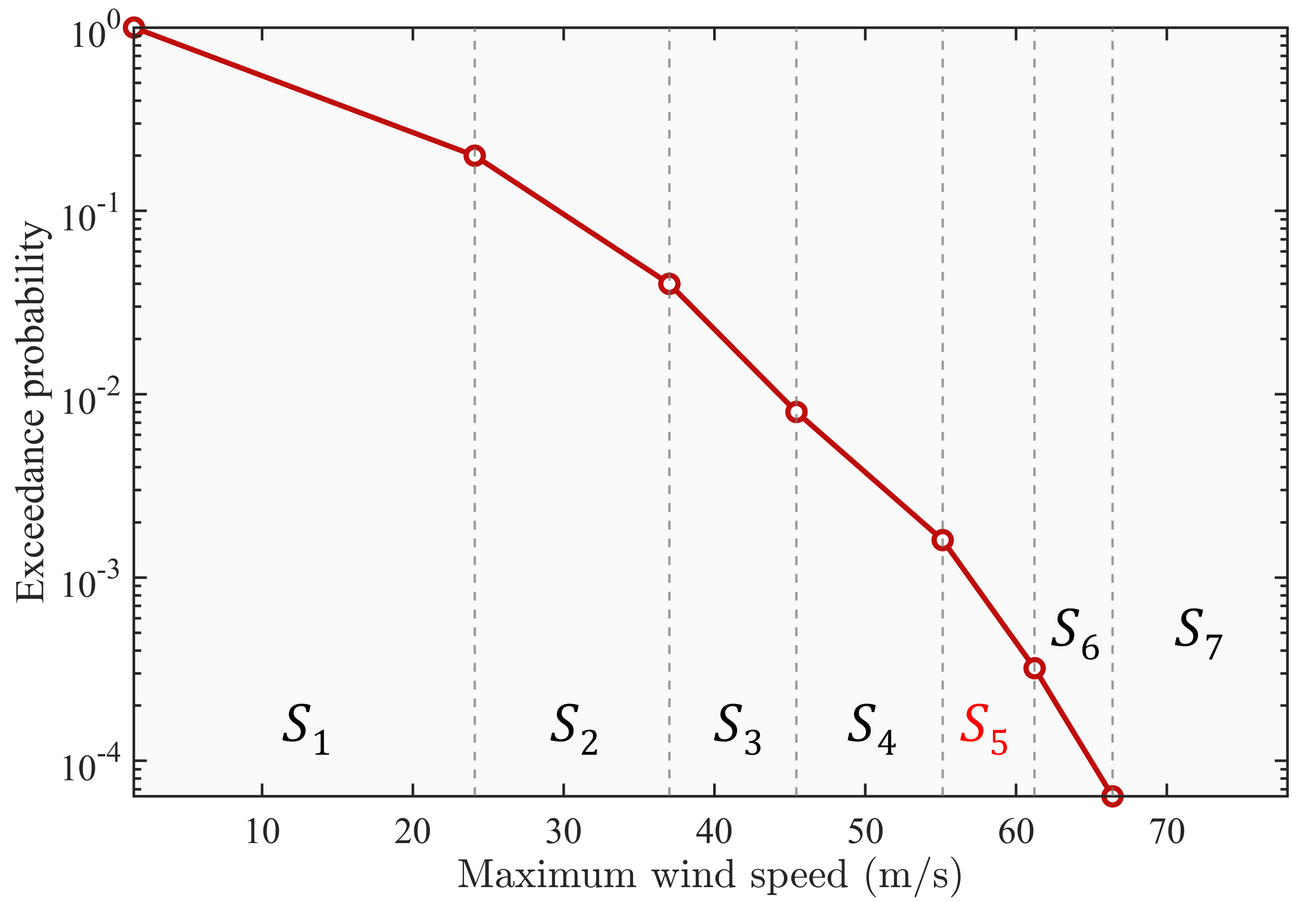}
  \end{adjustbox}
  \caption{Nominal exceedance curve for peak 1-hour mean wind speed at the reference location. Vertical dashed lines mark the sample-derived boundaries of the seven GSS strata. The fifth stratum, $\mathbb{S}_5$, spans 55.13--61.23~m/s and was selected for hydrodynamic simulation.}
  \label{fig:hazard_curve}
\end{figure*}

The case-study dataset was constructed for a single severe-wind stratum using the two-phase GSS procedure described in Sec.~\ref{subsubSec:gss_hurricane_scenarios}. In Phase I, storms generated by the parametric hurricane model were ranked by $V^*_{\mathrm{ref}}$, the peak 1-hour mean wind speed at the reference location over the 18~h event. With a target conditional exceedance probability of $p=0.2$, the sample-derived thresholds were approximately 24.1, 37.0, 45.4, 55.1, 61.2, and 66.4~m/s, defining the seven strata shown in Fig.~\ref{fig:hazard_curve}. The fifth stratum, $\mathbb{S}_5$, was selected for hydrodynamic simulation. Its lower and upper thresholds in the original ensemble were 55.13 and 61.23~m/s, respectively. Under the nominal GSS weighting in Eq.~\eqref{eq:strata_prob}, the probability of exceeding the lower threshold is $p^4=0.0016$, and the probability assigned to the interval is $p^4(1-p)=0.00128$. Both weights refer to an individual hurricane from the modeled population.

Each subset simulation level in Phase I comprised 400 storms. The 80 storms with the highest values of $V^*_{\mathrm{ref}}$ supplied the starting states for the next level, with each chain contributing five states including its starting state. For sampling, the six hurricane parameters were represented in transformed standard-normal coordinates. Component-wise Metropolis-type updates used uniform proposal increments over $[-0.25,0.25]$ in these coordinates. To evaluate $V^*_{\mathrm{ref}}$ for each storm, the resulting state was mapped back to physical hurricane parameters using the distributions and dependence structure specified in Sec.~\ref{SubSec:hurricane}. The chains were run without separate burn-in or thinning. At the level corresponding to exceedance of the lower threshold of $\mathbb{S}_5$, the 320 storms with the lowest values of $V^*_{\mathrm{ref}}$ fell within the selected stratum. These storms were retained for Phase II and supplemented by a further 320 storms generated by advancing the chains within the same interval. Together, they supplied 640 distinct hurricane realizations for the hydrodynamic simulations.

Each of the 640 hurricane scenarios supplied the regional wind and pressure fields for a separate 18~h hydrodynamic simulation, as described in Sec.~\ref{SubSec:site_des}. For each storm, the community water-level field was recorded at the start of the simulation and every 10~min thereafter, giving a sequence of 109 fields. At the same output times, the emulator input vector in Eq.~\eqref{eq:theta_def_framework} contained the wind speed at the reference location in meters per second, the meteorological wind direction represented by a single angle in $[0^\circ,360^\circ)$, and the eastward and northward storm-center coordinates in meters relative to that location. The data were partitioned by hurricane before extracting snapshots for network training, so all 109 fields from a storm remained together. Of the 640 storms, 600 formed the development set, with 540 used to fit the network parameters and 60 used to monitor validation loss and determine early stopping. Normalization factors were computed from the full 600-storm development set, as detailed in Sec.~\ref{SubSec:calibrate model}. The remaining 40 storms were reserved for testing and excluded from preprocessing and model-selection decisions. Performance on these storms therefore measures the emulator's ability to reproduce hydrodynamic responses for held-out members of the sampled severe-wind ensemble.


\subsection{Calibration of the Proposed Framework}
\label{SubSec:calibrate model}

Calibration followed the two-stage procedure described in Sec.~\ref{subsubSec:emulator_training_application}. Of the 640 storms, 40 were held out for testing, leaving 600 for model development. In the first stage, 540 of these 600 storms supplied the water-level snapshots used to fit the CAE, while the remaining 60 were used to monitor validation loss. Each fitting storm contributed 109 snapshots, giving 58,860 fields for learning the spatial representation of community water levels. The positive free-surface elevations were normalized by dividing by their maximum absolute value over the 600 development storms, including the 60 reserved for validation. As detailed in Table~\ref{tab:cae_config}, the encoder's three strided convolutional layers transformed each single-channel $256\times256$ water-level field into 128 feature maps, each of size $32\times32$. Three transposed-convolutional layers then reconstructed the field on the original community grid. The encoder and the first two decoder layers used ReLU activations, and the final decoder layer used a sigmoid, which bounds the reconstructed elevation between zero and one on the normalized scale. The same development-set scaling was applied to the 40 held-out storms, with any normalized reference elevations exceeding one retained at their computed values. The CAE parameters were fitted in batches of 64 snapshots by minimizing the reconstruction loss in Eq.~\eqref{eq: cae loss}.

\begin{figure*}[hptb]
  \centering
  \begin{adjustbox}{max width=\linewidth}
    \includegraphics[scale=0.7]{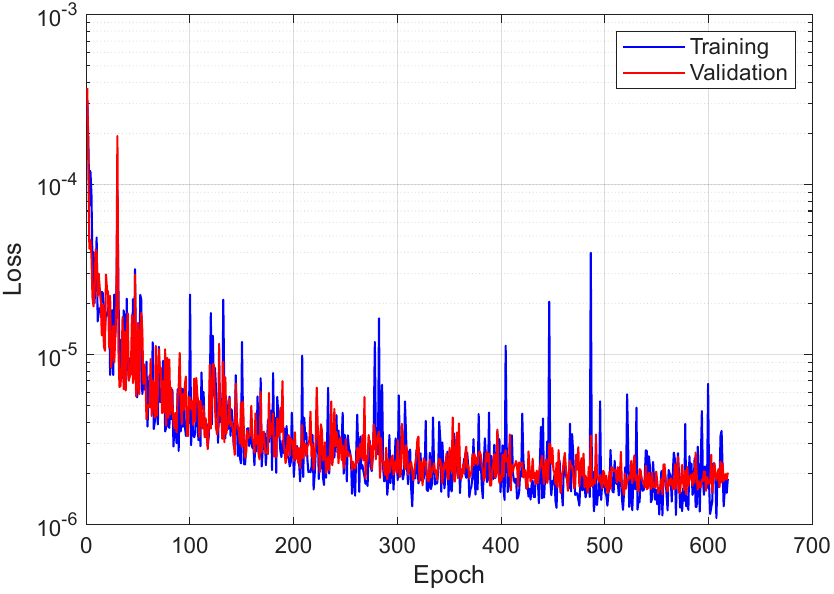}
  \end{adjustbox}
  \caption{Training and validation MSE for CAE reconstruction of normalized community water-level fields.}
  \label{fig:err_cae}
\end{figure*}

\begin{figure*}[hptb]
  \centering
  \begin{adjustbox}{max width=\linewidth}
    \includegraphics[scale=0.7]{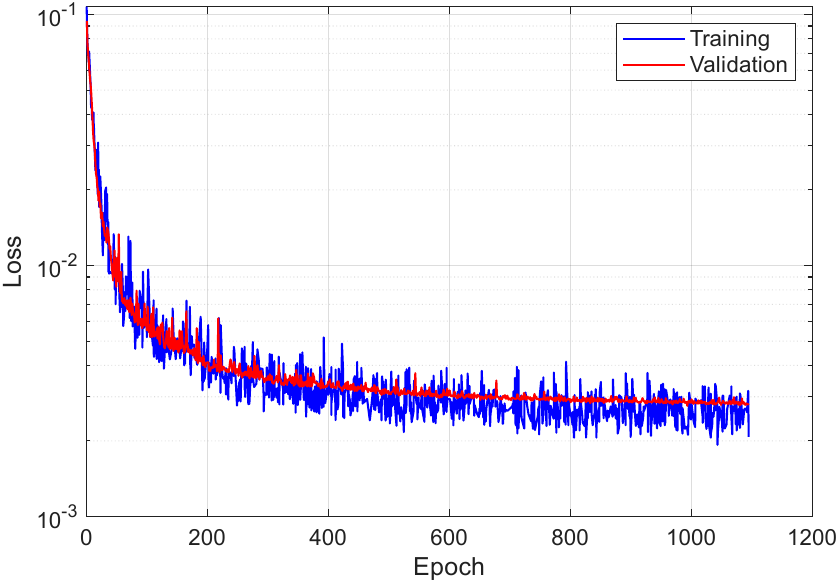}
  \end{adjustbox}
  \caption{Training and validation MSE for recurrent prediction of the normalized spatial features encoded by the CAE.}
  \label{fig:err_convgru}
\end{figure*}

In the second stage, the recurrent model in Table~\ref{tab:gru_config} was trained in batches of eight storms. The hurricane inputs and encoded targets were scaled by their corresponding maximum absolute values over the 600 development storms. Both stages used the Adam optimizer with an initial learning rate of $10^{-3}$. The learning rate was multiplied by 0.8 at each of the following epochs reached during training: 5, 10, 50, 75, 100, 190, 195, 200, 250, 300, 400, 450, 480, 550, 670, 800, and 900. For each stage, the loss on the 60 validation storms determined the stopping point after 100 consecutive epochs without improvement. Figures~\ref{fig:err_cae} and~\ref{fig:err_convgru} show the training and validation losses for the two objectives. The CAE reconstruction MSE reached values of order $10^{-6}$ on the normalized water-level scale, while the recurrent MSE measures the discrepancy between predicted and encoded features on their separately normalized scale. Training on an NVIDIA GeForce RTX 5090 graphics processing unit required approximately 3.4~h for the CAE and 6.1~h for the recurrent model, for a total of 9.5~h. The assessment in Sec.~\ref{SubSec:results} evaluates the resulting predictions in meters against the hydrodynamic fields for the 40 held-out storms.

\begin{table}[htbp]
  \centering
  \begin{threeparttable}
    \caption{Encoder and decoder configuration used to reconstruct community water-level fields.}
    \label{tab:cae_config}
    \footnotesize
    \setlength{\tabcolsep}{4pt}
    \begin{tabular}{@{}l l c c c c@{}}
      \hline
      Component & Layer & Input channels & Output channels & Kernel & Stride \\
      \hline
      \multirow{3}{*}{Encoder}
        & Conv2D & 1  & 32  & $3\times3$ & $2\times2$ \\
        & Conv2D & 32 & 64  & $3\times3$ & $2\times2$ \\
        & Conv2D & 64 & 128 & $3\times3$ & $2\times2$ \\
      \hline
      \multirow{3}{*}{Decoder}
        & Conv2DTranspose & 128 & 64 & $3\times3$ & $2\times2$ \\
        & Conv2DTranspose & 64  & 32 & $3\times3$ & $2\times2$ \\
        & Conv2DTranspose & 32  & 1  & $3\times3$ & $2\times2$ \\
      \hline
    \end{tabular}
    \begin{tablenotes}
      \footnotesize
      \item Kernel and stride dimensions are given along the two spatial axes.
    \end{tablenotes}
  \end{threeparttable}
\end{table}

\begin{table}[htbp]
  \centering
  \begin{threeparttable}
    \caption{Recurrent model configuration and tensor dimensions for one hurricane sequence.}
    \label{tab:gru_config}
    \footnotesize
    \setlength{\tabcolsep}{4pt}
    \begin{tabular}{@{}l l c c@{}}
      \hline
      Component & Layer & Input dimensions & Output dimensions \\
      \hline
      \multirow{5}{*}{Input projection}
        & FC      & $4\times109$    & $64\times109$ \\
        & FC      & $64\times109$   & $256\times109$ \\
        & FC      & $256\times109$  & $512\times109$ \\
        & FC      & $512\times109$  & $1024\times109$ \\
        & Reshape & $1024\times109$ & $1\times32\times32\times109$ \\
      \hline
      Recurrent update & ConvGRU
        & $1\times32\times32\times109$
        & $128\times32\times32\times109$ \\
      \hline
      Latent prediction & Conv2D
        & $128\times32\times32\times109$
        & $128\times32\times32\times109$ \\
      \hline
    \end{tabular}
    \begin{tablenotes}
      \footnotesize
      \item The last dimension gives the 109 output times for one storm. Before reshaping, the first dimension gives the number of features. After reshaping, the first dimension gives the number of channels, and the next two give the numbers of rows and columns in each feature map.
    \end{tablenotes}
  \end{threeparttable}
\end{table}

\subsection{Results}
\label{SubSec:results}

\subsubsection{Spatiotemporal Prediction of Community Water Levels}
\label{Sec: pred perf}

\begin{figure*}[hptb]
  \centering
  \includegraphics[width=0.94\linewidth]{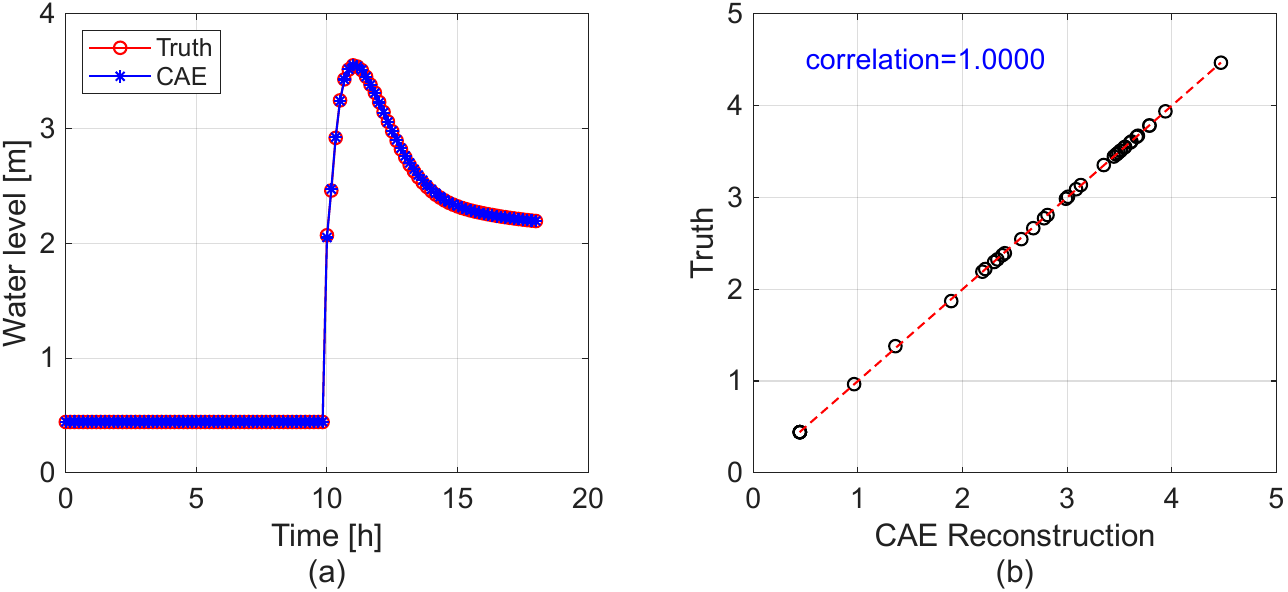}
  \caption{CAE reconstruction of water levels at the selected community grid point: (a) Reference and reconstructed water-level histories for one test storm; and (b) Reconstructed and reference peak water levels over the 18~h window for all 40 test storms. Water levels are in meters relative to MSL. The hydrodynamic reference is labeled ``Truth''.}
  \label{fig:cae_pred}
\end{figure*}

\begin{figure*}[t]
  \centering
  \includegraphics[width=\linewidth]{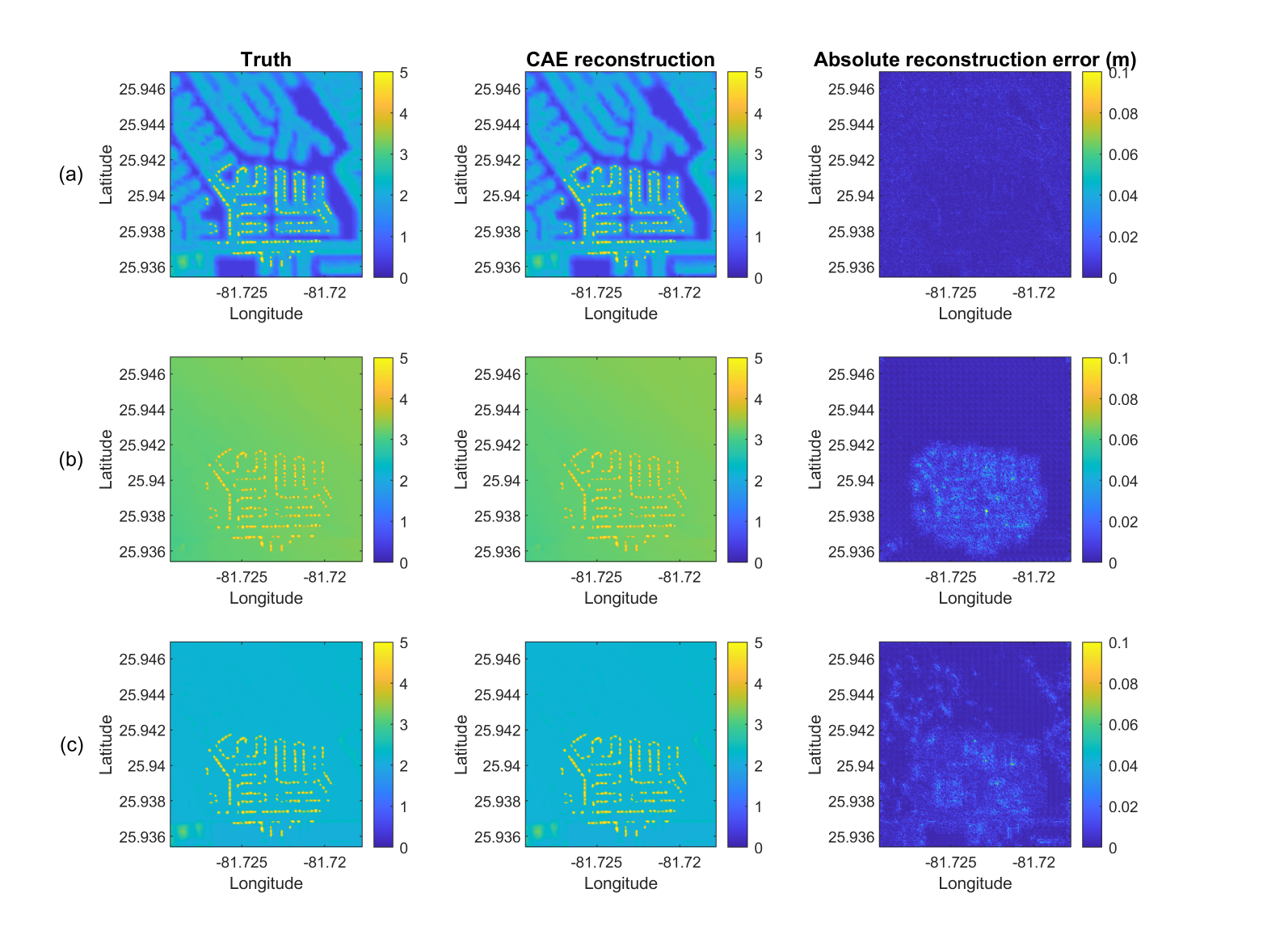}
  \caption{Spatial reconstruction of community water levels by the CAE for the illustrated test storm: (a) 6~h; (b) 12~h; and (c) 18~h after the start of the simulation. Each row shows, from left to right, the reference field, the reconstructed field, and the absolute reconstruction error. Water levels are in meters relative to MSL and errors are in meters.}
  \label{fig:cae_time}
\end{figure*}

The 40 held-out hurricanes in $\mathbb{S}_5$ provide a common basis for assessing the two stages of the framework. The first assessment examines how closely the CAE reconstructs the hydrodynamic solution when a reference water-level field is supplied to its encoder. The second examines how closely the complete emulator predicts that field from the four prescribed hurricane inputs. For the pointwise comparisons, a storm and a community grid point were selected at random during examination of the test results. Figure~\ref{fig:cae_pred}(a) shows that the CAE reconstruction follows the reference water level through the abrupt rise at approximately 10~h, the peak near 11~h, and the subsequent decline. At the same grid point, the reconstructed and reference peaks for the 40 test storms lie close to the line of equality, with a correlation coefficient of 1.0000 at the precision shown in Fig.~\ref{fig:cae_pred}(b). The corresponding spatial comparison in Fig.~\ref{fig:cae_time} shows that the CAE also preserves the principal features of the reference fields as the distribution of water levels across the community changes between 6, 12, and 18~h.

\begin{figure*}[hptb]
  \centering
  \includegraphics[width=0.94\linewidth]{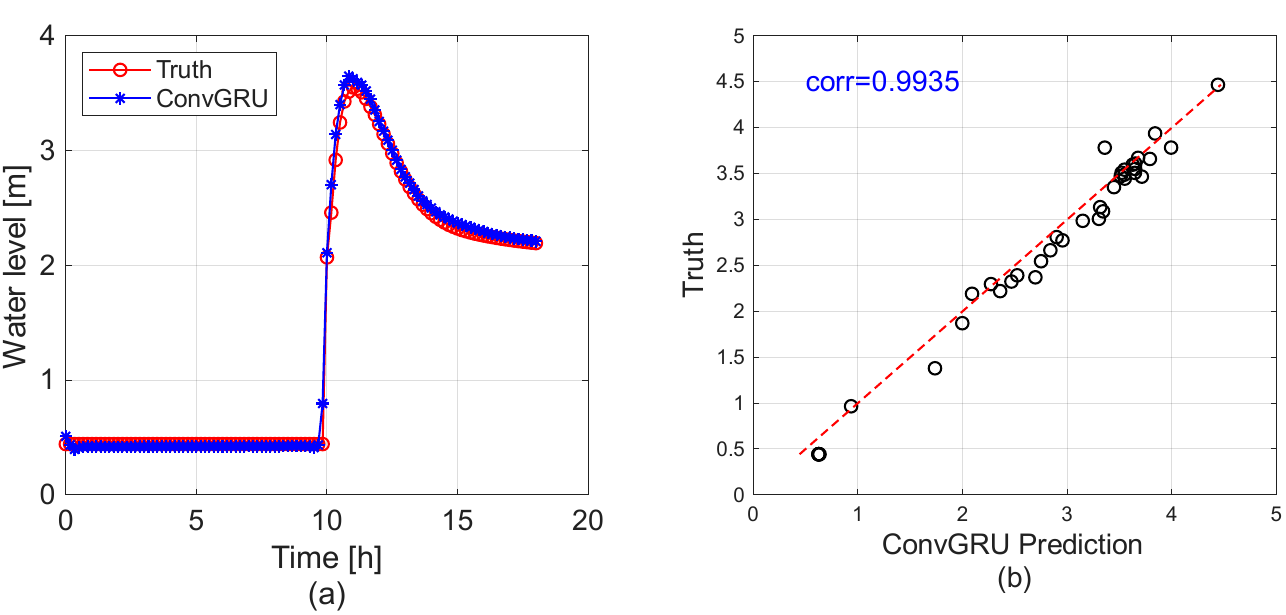}
  \caption{Water levels predicted from hurricane inputs at the selected community grid point: (a) Reference and emulated water-level histories for one test storm; and (b) Emulated and reference peak water levels over the 18~h window for all 40 test storms. Water levels are in meters relative to MSL. The curve labeled ``ConvGRU'' includes decoding by the pretrained CAE.}
  \label{fig:convGRU_pred}
\end{figure*}

\begin{figure*}[t]
  \centering
  \includegraphics[width=\linewidth]{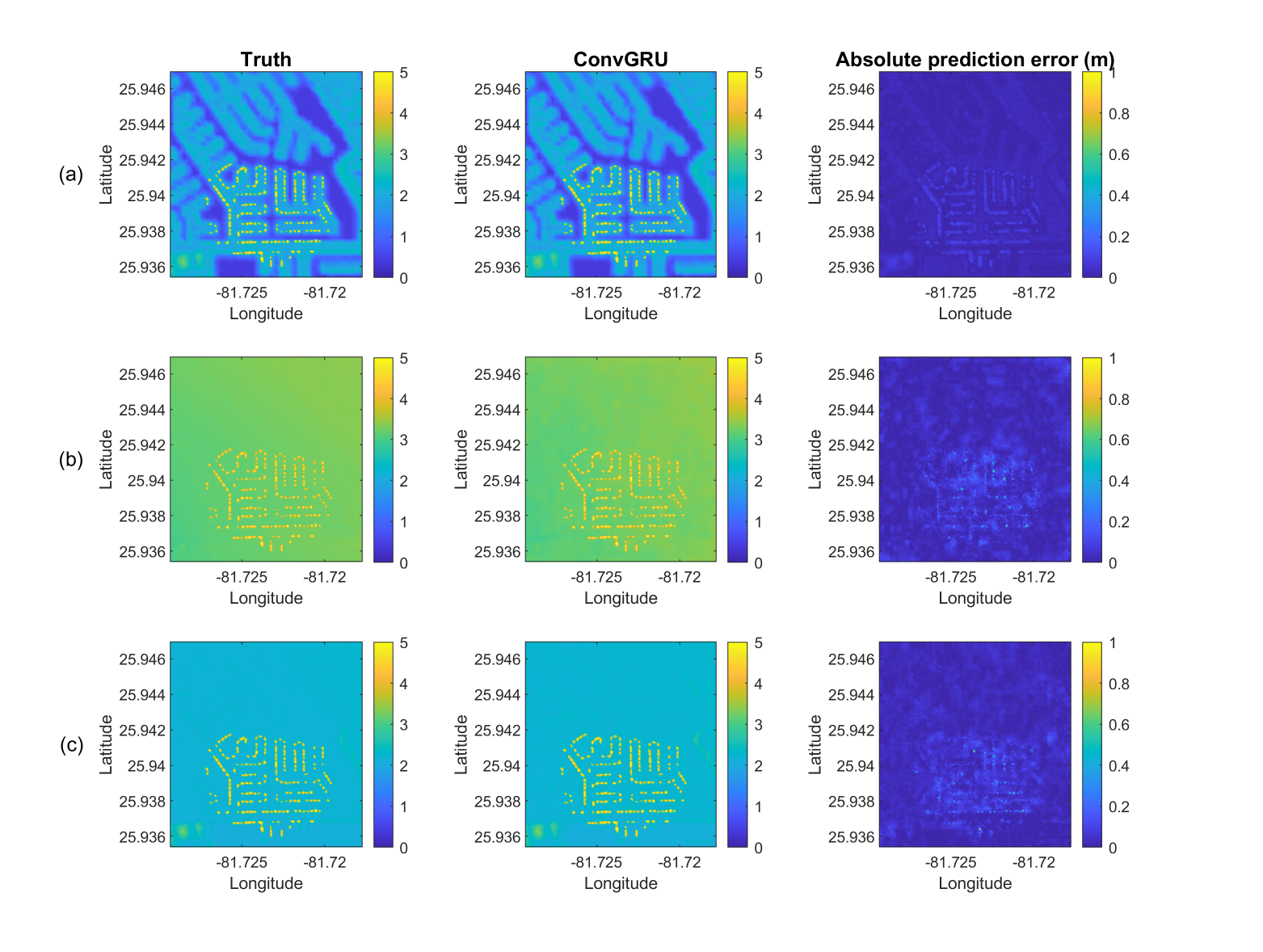}
  \caption{Spatial prediction of community water levels from hurricane inputs for the illustrated test storm: (a) 6~h; (b) 12~h; and (c) 18~h after the start of the simulation. Each row shows, from left to right, the reference field, the field predicted by the complete emulator, and the absolute prediction error. Water levels are in meters relative to MSL and errors are in meters.}
  \label{fig:convgru_time}
\end{figure*}

For the complete emulator, the ConvGRU predicts the spatial features from the hurricane input sequence, and the pretrained decoder maps those features to water levels on the community grid. At the illustrated point, the predicted history captures the timing of the rapid rise and the subsequent decline, with a slightly higher peak than the hydrodynamic reference for this storm (Fig.~\ref{fig:convGRU_pred}(a)). Across the 40 test storms, the correlation between predicted and reference peaks at this point is 0.9935. Figure~\ref{fig:convGRU_pred}(b) shows both the close association across the range of peak levels and the scatter in individual predictions about the line of equality. The maps in Fig.~\ref{fig:convgru_time} extend the comparison across the community for the illustrated storm. The emulator reproduces the spatial variation evident at 6~h, the higher water levels across much of the community at 12~h, and their decline by 18~h. The right-hand column shows where the predicted and reference fields differ at each of these times.

The peak levels in Figs.~\ref{fig:cae_pred} and~\ref{fig:convGRU_pred} are maxima over the prescribed 18~h window. The reference simulations provide context for interpreting the water levels at the end of that window. For each of the 640 storms, the increase in water level relative to its initial value was evaluated at each grid point, and the largest increase across the community was tracked through time. In 515 storms, this quantity at 18~h was still at least half its maximum over the simulated interval. In storms 185 and 640, it reached its maximum at the final output time. Thus, the 18~h histories can include a substantial post-peak decline, as in the illustrated example, while water levels elsewhere in the ensemble remain elevated or reach their recorded peak at the end of the simulation.

Once trained, the emulator produced the full sequence of 109 community water-level fields in an average of 0.17~s per hurricane on the NVIDIA GeForce RTX 5090 used for training. This value was obtained from a single timed batch of 20 storms, with the model already loaded and no separate warm-up run. The measurement included input preparation, recurrent prediction, decoding, inverse normalization, and data transfer. For comparison, archived logs for the original 320 hydrodynamic simulations on the University of Michigan Great Lakes cluster gave a mean runtime of approximately 7~h per hurricane, with each job requesting one compute node, one Message Passing Interface process, and 3~GB of memory. These timings describe the costs on the respective computing platforms. After the reference dataset had been generated and the two training stages completed in 9.5~h, additional prescribed storms could be evaluated at the measured batch inference cost.


\subsubsection{Trainable Parameter Requirements}
\label{Sec: compar}

The preceding results demonstrate how the proposed emulator predicts a $256\times256$ community water-level field from four hurricane descriptors at each output time. The number of trainable parameters required for this mapping depends on both the spatial dimensions of the feature map produced by the hurricane-input projection and the way the water-level features are represented for the recurrent model. Related approaches to storm-surge prediction include the convolutional recurrent architecture of \citet{adeli2023advanced} and the CAE coupled to hierarchical temporal prediction by \citet{saviz2025advancing}. To examine the two design choices, parameter counts were evaluated for selected configurations as the number of grid points $n_1n_2$ in the water-level field increased. The alternative configurations were evaluated from their layer dimensions, while the predictive results in Sec.~\ref{Sec: pred perf} were obtained with the trained emulator.

\begin{figure*}[htbp]
  \centering
  \includegraphics[width=0.6\linewidth]{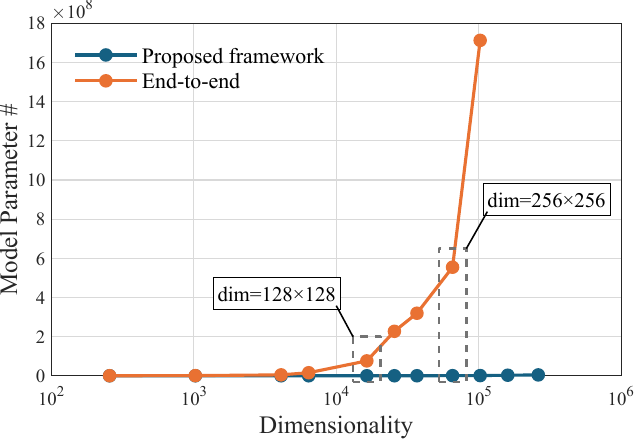}
  \caption{Trainable parameter counts for the complete proposed emulator and the direct-output recurrent configuration (labeled ``End-to-end'') as a function of the number of grid points in one water-level field. The proposed count includes the CAE, the FC input projection, the ConvGRU, and the output convolution.}
  \label{fig:endtoend}
\end{figure*}

The first comparison considers the projection of the hurricane inputs. In the direct-output configuration shown in Fig.~\ref{fig:endtoend}, the FC layers project the storm descriptors onto the full water-level grid before recurrent processing. The proposed framework projects the storm inputs into a single feature map in the reduced space, and the pretrained decoder reconstructs the community water-level field from the features predicted by the recurrent model. In the case study, the final FC layer produces 1,024 values for a $32\times32$ feature map, compared with 65,536 for a direct projection onto the $256\times256$ community grid. This 64-fold narrower projection requires fewer trainable weights because each output connects to every unit in the preceding layer. At the case-study resolution, the direct-output configuration reaches approximately $5.5\times10^8$ trainable parameters in Fig.~\ref{fig:endtoend}, whereas the count for the complete proposed framework remains near the base of the plotted scale. Convolutional kernels share weights across grid locations, although the width of the FC projection still depends on the spatial dimensions of the projected feature map. The plotted counts therefore describe the evaluated architectures, while memory use and computational work also depend on the sizes of the feature tensors processed at each time step.

\begin{figure*}[htbp]
  \centering
  \includegraphics[width=0.6\linewidth]{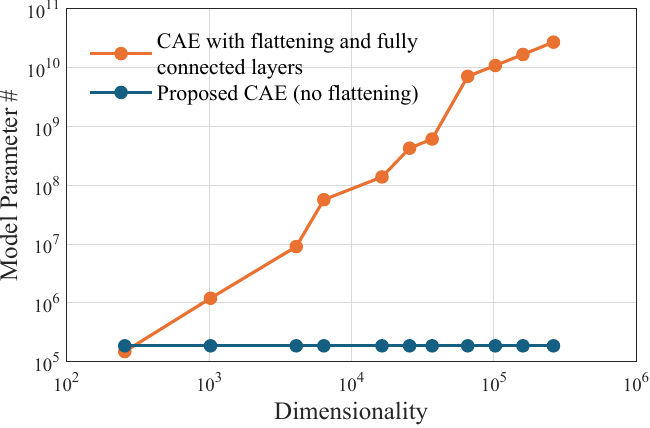}
  \caption{Trainable parameter counts for two CAE configurations as a function of the number of grid points in one water-level field. At each grid size, both CAEs use the same convolutional layers. One retains the latent feature tensor, and the other applies FC layers to the flattened features.}
  \label{fig:caeflat}
\end{figure*}

The second comparison isolates the representation learned by the CAE. At each grid size in Fig.~\ref{fig:caeflat}, both autoencoders use the same convolutional configuration. One retains the encoded features as a spatial tensor, while the other flattens the tensor and passes the resulting vector through FC layers. Flattening itself only rearranges the entries. The additional parameters arise in the subsequent dense mapping, where each output unit is connected to every entry of the flattened vector. For the case-study encoder, the $128\times32\times32$ tensor contains 131,072 entries, so even a single such layer requires 131,072 weights per output unit. Figure~\ref{fig:caeflat} shows that the two CAEs have similar parameter counts at the smallest grid size examined, but their counts diverge as the water-level grid is refined. Retaining the tensor preserves the spatial organization needed by the ConvGRU and avoids this dense mapping of the flood features. The proposed emulator thus reserves its FC layers for the input projection, which maps the four hurricane descriptors to a single feature map in the reduced space.

\section{Summary and Conclusions}
\label{Sec:sum}

This work developed a framework for the rapid evaluation of community-scale water levels under prescribed hurricane scenarios. Generalized stratified sampling focuses the hydrodynamic simulations used to construct the dataset on hurricanes with the potential to produce severe coastal flooding, using peak wind speed at a reference location as the stratification variable. A convolutional autoencoder learns a spatial representation of the response from the resulting water-level fields, and the encoded fields supply the targets for learning how that response evolves with the storm. A convolutional gated recurrent unit predicts these spatial features from the storm-center trajectory and the wind speed and direction at the reference location, and the pretrained decoder recovers the water-level fields on the community grid. Retaining the spatial arrangement of the encoded features allows the recurrent network to predict their evolution directly in a reduced space. The architectural comparisons show how this choice reduces the width of the hurricane-input projection and avoids the additional trainable parameters associated with dense mappings of flattened flood features.

To illustrate the method, a case study was developed for a residential community on Marco Island, Florida, USA, using 640 simulated hurricanes drawn from an intensity stratum associated with severe coastal flooding. For each storm, the emulator predicted a sequence of 109 free-surface elevation fields on a $256\times256$ grid over 18~h. Across 40 storms reserved for testing, the correlation between predicted and reference peak water levels at a selected community grid point was 0.9935. The water-level time histories for a storm drawn at random from this set also illustrated the emulator’s ability to capture the rapid rise and subsequent decline at the same point. Across the community, the predicted fields at 6, 12, and 18~h reproduced the principal spatial patterns in the hydrodynamic solution. Together, these results demonstrate how the emulator can recover both the local response history and the evolving spatial pattern from the prescribed hurricane inputs.

The computational benefit arises when the trained emulator is used to evaluate additional storms. The reference hydrodynamic simulations averaged approximately 7~h per storm on the University of Michigan Great Lakes cluster. The two stages of emulator training required a total of 9.5~h on an NVIDIA GeForce RTX 5090 graphics processing unit. Once trained, the emulator produced all 109 water-level fields in an average of 0.17~s per storm in a batch of 20 on the same processor. This computational efficiency makes it feasible to evaluate thousands of additional hurricane scenarios within the modeled intensity range, enabling statistical characterization of the timing, magnitude, and spatial distribution of water levels across the community. The framework could also support flood risk analysis, engineering decision-making, and real-time flood prediction using forecast storm inputs.

\section*{Acknowledgments}
\label{Sec:acknowledgments}

This research was supported in part by the U.S. National Science Foundation under award numbers CMMI-2118488 and CMMI-2343351. The funder had no role in the study design, analysis, manuscript preparation, or decision to submit the article for publication.


\section*{Declaration of competing interest}
\label{Sec:competing_interest}
The authors declare that they have no competing interests.

\section*{Data availability}
\label{Sec:data_availability}
Data will be made available on request.

\section*{Declaration of generative AI and AI-assisted technologies in the manuscript preparation process}
\label{Sec:ai_declaration}
During manuscript preparation, OpenAI Codex was used to assist with manuscript revision, consistency checks, and bibliographic formatting, and Consensus was used to assist literature screening. The authors reviewed and edited the manuscript and take full responsibility for its content.

\bibliographystyle{elsarticle-harv}
\bibliography{Bib_R0}

\end{document}